\documentclass[11pt]{article}

\usepackage{lineno}

\usepackage[most]{tcolorbox}

\usepackage[margin=1in]{geometry}
\usepackage{times}
\usepackage{hyperref}
\usepackage{natbib}
\usepackage{graphicx} 

\usepackage[all]{xy}

\usepackage{xcolor}
\usepackage{listings}
\usepackage{amssymb}
\usepackage{amsthm}
\usepackage{algorithm}
\usepackage{algpseudocode}
\usepackage{verbatim}
\usepackage{longtable}
\usepackage[flushleft, para]{threeparttable}

\usepackage{etoolbox}
\AtBeginEnvironment{tabular}{\small}
\AtBeginEnvironment{tabularx}{\small}

\usepackage[normalem]{ulem}

\usepackage{subfigure}
\usepackage{lipsum}
\usepackage{amsmath} 

\usepackage{lscape}

\title{Determinants of Wealth Inequality in the Game of Diplomacy:\\ An  economic and computational perspective}
        \author{  Julia W\l{}odarczyk \\   {\small University of Economics in Katowice}  \\{\small{julia.wlodarczyk@ue.katowice.pl}}  \and Andrew Zadrozny \\ 
                {\small aZadrozny Research}  \\ {\small azadroznyresearch@gmail.com } 
        \and Kripa Rajshekhar \\ {\small Metonymize} \\ {\small kripa@metolabs.com} \and Wlodek Zadrozny \\ {\small UNC-Charlotte } \\ {\small wzadrozn@charlotte.edu}}

\date{\today}

\begin{document}
\maketitle
\begin{abstract}
    
This paper presents the first comprehensive analysis of wealth inequality within the strategic game of Diplomacy, addressing a significant gap in existing literature, which typically focuses on tactics, cooperation, and deception rather than distributional outcomes. Utilizing an anonymized dataset of over 1 million records corresponding to players’ winnings (supply centers and all territories) at the end of the game, we calculate Gini coefficients to quantify inequality. The analysis reveals that Diplomacy exhibits moderate-to-high inequality (Gini $=$ 0.56 for supply centers and 0.52 for all territories), comparable to real-world economies such as Spain or South Korea.

Fractional logit and beta regressions reveal that wealth inequality in strategic environments is not merely a result of individual skills but is structurally shaped by institutional rules, communication, and path-dependent accumulation. 
In particular, higher player count and longer game duration are associated with increased inequality. Moreover, the possibility to engage in private communication significantly increases wealth disparities compared to no-communication environments, as it facilitates complex coalitions and betrayals. However, high levels of overall communication activity tend to reduce inequality, though inequality in communication itself (dominance by one speaker) correlates positively with wealth inequality at the end of the game. Finally, preliminary results suggest the presence of AI agents has a significant impact on wealth distribution, confirming that Diplomacy is a relevant laboratory for studying human-AI collaboration and competition.

Keywords: Diplomacy Game, Artificial Intelligence Agents, AI Agents, Wealth Inequality, Wealth Distribution, Gini.
    
\end{abstract}

\section{Introduction}

The presented research is the first analysis of distributions of players' winnings within the game of Diplomacy. This adds to a growing body of research that analyzes behavior and winnings within online multiplayer games. However, despite long fascination of economists and computer science researchers with games, there has been limited inequality analysis. The existing literature on Diplomacy focuses on tactics, cooperation, and deception, but does not analyze all the outcomes of these actions, including inequality in assets possessed at the end of the game. This constitutes an important research gap that we cover in this paper. From the perspective of analyzing inequality, online Diplomacy offers advantages compared to commonly studied games such as Chess, Go, and Bridge. From a game structure perspective, there is variance in results; players can face complete elimination, defeats or draws with varying holdings, as well as victory. Additionally, it is impossible for a player to win the game by themselves; the structure of the game requires both alliances and backstabbing, and players have shared as well as competing interests. The social aspect of Diplomacy places it as a unique environment that combines complex social relations, competing motivations, and assets.
Finally, Diplomacy games may involve both humans and bots, which is of interest given the growth of agentic AI from 2025 onward, and some results are presented here. This means that studying the game of Diplomacy offers a great opportunity for interdisciplinary research that combines economics and artificial intelligence.

\medskip
\noindent
\textbf{Research goals:} 
Using Meta's available anonymized dataset of Diplomacy games to (1)  Analyze and
describe the statistical distribution of winnings; (2)  
Compare the wealth distributions in the game with models of inequality in economics; (3) Investigate how the presence of AI agents (bots) influences the winnings and inequality. 

This first-of-its-kind analysis extends the known results about the Diplomacy game itself, attempts to compare with knowledge on the distribution of wealth in human societies, and contributes to the ongoing important discussions on collaboration and competition between humans and AI agents. 

\medskip
\noindent
\textbf{Article data:} 
\noindent
The game of Diplomacy and a corresponding dataset of games are
described in \cite{bakhtin2022humanlevel} in the context of building an AI agent, CICERO, to achieve human-level performance in this game. 
The original dataset includes detailed move-level information from over 184,000 games played online
({\scriptsize{\url{webDiplomacy.net}}}), containing more than 112 million moves and almost 20 million messages
exchanged between players. This article uses only an anonymized portion of the Meta data (licensed to the authors through {\scriptsize{\url{https://ai.meta.com/research/request-for-proposal/towards-human-AI-cooperation/}}}). 

\medskip
\noindent
\textbf{Article method:} After extracting games with complete data and further identifying their subclasses (types of games: humans-only, humans-bots), we perform statistical analysis, focusing on the distribution of winnings. An open-source collection of tools used in this analysis is provided on GitHub. 

\medskip
\noindent
\textbf{Results: }
This article's analysis focuses on the distributions of winnings of human and AI agents and provides descriptive statistics and measures of inequality using  Gini coefficients, obtaining a mean Gini coefficient of 0.5617 for supply centers (SCs) and 0.5206 for all territories. Finally, we provide additional context from the relevant literature on economics of inequality and on AI agents in games. 

\noindent
\section{Brief overview of the literature}\label{sec:lit}

Compared to the vast amount of work published on economic inequality and the rapidly expanding body of publications on AI agents in games, the literature on Diplomacy is sparse.  
In this section, we start with the latter and augment it with a few relevant references to AI agents playing games. 
Additionally a very brief overview of economic and institutional work on wealth inequality is provided, followed by a few references to modeling economic inequality using games.

\medskip

\noindent
\textbf{Diplomacy:}
The authors did not find any references analyzing the distributions of winnings in the game. The most extensive statistical analysis of the game, from the point of view of which powers have what kind of advantage, was done in  \cite{burton2006bestpowers,burton2007supplycenters,burton2007solos}, 
showing how apparently qualitative features of negotiation, geography, and timing can be formalized as measurable strategic asymmetries. Another source on strategy and probabilities of winning is \cite{BrotherBored2019}.
\cite{paquette2019nopress} use deep learning to analyze 150K human games and create a competitively playing model. Their statistical analysis complements the cited above work of Burton. 
\cite{peskov2020takes} analyze 17,289 messages from the Diplomacy community, annotated by the sender for their intended truthfulness and by the receiver for their perceived truthfulness. Even though their work does not examine the winning statistics, it opens the question of how the game dialogues correlate with the distribution of winnings. 
\cite{kramar2022negotiation} analyze negotiation models and algorithms for the game. The importance of communication in the game is investigated, e.g., in \cite{wongkamjan-etal-2025-trust,wongkamjan2024more}.
\cite{baldwin2025impact} also focus on communication and develop a model based on “means, motive, and opportunity” to analyze the agents' perception of threats and analyze styles of play. 

\medskip

\noindent
\textbf{AI agents and games}: 
Multi-agent distribution dynamics research spans from macro-simulations to classic board games. For example, for long-horizon autonomous systems, \cite{akkil2026emergence} utilize the Emergence World environment to track resource allocation and inequality metrics like the Gini coefficient among LLM agents; in contrast, \cite{eberhardinger2025towards} focuses on localized strategic baselines, exploring pattern-based decision structures in deterministic games, such as Tic-Tac-Toe and Connect-4. 
Recently published 
\cite{chen2026ai} provide an overview of AI agent landscape arguing for the development a new branch of behavioral sciences.\footnote{Interestingly, this can be viewed as echoing H. Simon's successful argument for  "the sciences of the artificial," including AI \cite{simon2019sciences}. 
The arguments in \cite{chen2026ai} are new, with a focus on "position[ing] AI Agent Behavioral Science as a necessary
complement to traditional model-centric approaches."}

\medskip

\noindent
\textbf{Economic and institutional aspects of wealth inequality:} The literature on wealth inequality provides a useful framework for understanding the concentration of resources and bargaining power in competitive environments. Such concentration often emerges as an endogenous feature where structural accumulation leads to widening inequality \citep{piketty2014capital}, while concentrated wealth directly translates into political influence and bargaining power \citep{Sen1973}. This perspective is highly relevant to Diplomacy, where a player’s perceived power is directly related to his wealth and weaker powers form coalitions to mitigate the dominance of the strongest players. Wealth concentration is further exacerbated by rent-seeking and the exploitation of information asymmetries \cite{stiglitz2002information}. Furthermore, early-game advantages in Diplomacy can be perceived as inherited capital that compounds over the course of the game in line with the findings that bequests and intergenerational transmission are primary drivers of wealth concentration at the "upper tail" of the wealth distribution,  \citep{davies2000distribution}.

The institutional perspective offers a complementary lens for analyzing wealth dynamics. In economics, institutions are defined as the “rules of the game” that govern conflict and cooperation, structure incentives, and reduce uncertainty \citep{north1990institutions}. Institutions moderate economic forces by structuring incentives for collective action, coalition formation, and betrayal \citep{olson1965logic}, while effective cooperation requires a foundation of monitoring, graduated sanctions, and legitimacy \citep{ostrom1990governing}. \cite{acemoglu2012nations} argue that persistent inequality often stems from elites designing extractive institutions to channel resources to themselves, subsequently blocking reforms that would improve aggregate welfare to preserve their power. Over the course of the game, distributional outcomes reflect "elite-commoner" stratification as resources become defensible and the "commons" shrink \citep{dow2023economics}. Finally, within Diplomacy, as \cite{10.1093/oxfordhb/9780197539484.013.34} suggest, wealth should not be understood solely as a stock of net assets, but as a socially and legally enforced claim on those assets. This shifts attention to the role of social enforcement in wealth dynamics—a concept especially relevant to Diplomacy, where increasing asset wealth may actually weaken a player's claims by incentivizing others to form counter-coalitions. 

\medskip

\noindent
\textbf{Works at the intersection of games and analysis of inequality:}
Diplomacy allows us to explore wealth inequality trends from a \textit{small}-system economic perspective where the participants are humans or humans and AI agents. This complements the works that either discuss game-theoretic models of wealth or the inequality in games played by AI agents. A previous work 
by \cite{fuchs2014behavioral} is an example of inequality analysis performed on an online \textit{massive} multiplayer game Pardus, and "find that wealth distributions in the virtual world are very similar to those in Western countries" --- the Gini coefficient is found to be G$\sim$0.65 (cf. \cite{ubs2025globalwealth}). 
In contrast, \cite{mengesha2025evolutionary} focus on inequality stratification that arises in games with agents and observe: 
"the system can settle into multiple stable equilibria, leading to enduring wealth stratification. Even with identical initial conditions and rules, some agent communities gravitate toward high-payoff cooperative regimes, while others remain in low-payoff conventions."
On the positive note, \cite{koster2022human} show that AI agents can design redistribution mechanisms that not only reduce wealth inequality, but are also preferred by humans. This is perhaps complemented by a game-theoretic model of class structures, using the Gini coefficient, employed by 
\cite{gunnthorsdottir2024productivity} to understand "the effectiveness of policies that modify incentives."

\section{The META dataset of Diplomacy games}{\label{dataset}}

This article uses the Diplomacy data licensed to the authors by by META through {\scriptsize{\url{https://ai.meta.com/research/request-for-proposal/towards-human-AI-cooperation/}}}. 
The complete dataset used to extract the data relevant for this article is a 16GB .SQLite file. 
 This article uses only a portion of it to  focus on the distribution of winnings.
The Meta dataset in its default form contains 11 tables, each distilling an aspect of the game to trackable fields. 
 
\medskip
\textbf{Refining the META Dataset:}
In order to utilize the original Meta dataset for the needs of this project, we created a new table 
\texttt{EOG\_Info}{\footnote{\textbf{Note:}
The query used to combine information from several tables can be found in {Github} {\scriptsize \url{https://github.com/andrewzadrozny/Meta-Diplomacy-Research}}}
 that brought together columns from various tables in the dataset. We use this new table to sum the number of territories each player had at the end of the game. In this new table, we bring together information about the game characteristics (including variant) and final move territory data for each player in the game. We also calculated the territory counts for each player at the end of the game, tracking Supply Territories and Non-Supply Territories separately (since Supply territories determine victory for players). From this table, there were 423 games with missing territory data for the final turn, so we excluded these games from the dataset.

 We also created a table, \texttt{EOG\_Total\_Messages}, to track the number of messages sent by each player in a game. We separately counted private and public messages sent. This means that the table contained the individual, end-of-game totals for private messages sent, public messages sent, and private messages received for each player.

The refined dataset includes 1,138,550 records on 184,161 games played by 80,757 users in 9 variants{\footnote{ For Diplomacy variants see {\scriptsize { \url{https://www.webdiplomacy.net/variants.php} and \url{https://diplomacyzines.co.uk/home/contents/alphabetical-list-of-variants-by-name/dates-numbers/}}.} 
}}.
Before analysis, the dataset was restricted to finished games,	
played by more than 2 players (we excluded variants “Classic - France vs Austria" and “Classic - Germany vs Italy").
We excluded 3 games with the number of turns bigger than 500 (treating them as outliers)	and games that ended before the 5th turn (trying to find a balance between a bigger dataset and game specificity).
In order to exclude games that ended prematurely, we excluded games where players had the following status: left (1), playing (387), and resigned (23,915). This left for our study games with players of the following status: won, defeated, survived, and drawn. The final sample size is N $=$ 120,411 games.

Lastly, communication data was not available for all of the games; the dataset includes communication data for a subsample of 43,267 games during which players sent a total of ca. 14,700,000 private and 1,357,806 public messages.

\noindent
\section{Methods of analysis}

\subsection{Descriptive analysis of the variables}

The distributional characteristics of the dataset are presented in Tables \ref{char1b} and \ref{char1}, for numerical variables and  categorical variables, respectively. 

\begin{table}[htbp]
\centering
\caption{Descriptive statistics of numerical variables}
\label{char1b}
\small
\begin{tabular}{lccccc}
\hline
\textbf{Variable} & \textbf{Obs} & \textbf{Mean} & \textbf{Std. dev.} & \textbf{Min} & \textbf{Max} \\ \hline
Number of turns & 120,411 & 18.92 & 8.02 & 5 & 238 \\ 
Phase duration (in minutes) & 120,411 & 2,900.36 & 1,768.06 & 5 & 14,400 \\ 
Total number of supply centers per player & 120,411 & 4.08 & 5.48 & 0 & 60 \\
Total number of territories other than supply centers per player & 120,411 & 4.69 & 5.60 & 0 & 80 \\
Total territories per player & 120,411 & 8.78 & 10.85 & 0 & 140 \\ \hline
Private messages sent & 43,267 & 24.99 & 41.72 & 0 & 1,208 \\ 
Public messages sent & 43,267 & 0.50 & 2.16 & 0 & 118 \\ 
 \hline
\end{tabular}
\end{table}

\begin{table}[htbp]
\centering
\caption{Descriptive statistics of categorical variables}
\label{char1}
\small
\begin{tabular}{llrr}
\hline
\textbf{Variable} & \textbf{Value} & \textbf{Frequency} & \textbf{Percent} \\
\hline
Variant & Classic (7 players) & 106,709 & 88.62 \\
 & World Diplomacy IX (17 players) & 1,566 & 0.03 \\
 & The Ancient Mediterranean (5 players) & 8,482 & 1.17 \\
 & Classic - Chaos (34 players) & 41 & 0.03 \\
 & Modern Diplomacy II (10 players) & 2,178 & 1.81 \\
 & Fall of the American Empire IV (10 players) & 1,409 & 7.04 \\
 & Known World 901 (15 players) & 26 & 0.02 \\
 \hline
Gameover & Drawn & 68,276 & 56.70 \\
 & Won & 52,135 & 43.30 \\
 \hline
Communication system & NoPress & 16,189 & 13.44 \\
 & PublicPressOnly & 1,851 & 1.54 \\
 & Regular & 101,576 & 84.36 \\
 & RulebookPress & 795 & 0.66 \\
\hline
Scoring system & Points-per-supply-center & 28,402 & 23.59 \\
 & Sum-of-squares & 4,424 & 3.67 \\
 & Unranked & 63,162 & 52.46 \\
 & Winner-takes-all & 24,423 & 20.28 \\
\hline
Game with a password & No & 108,202 & 89.86 \\
 & Yes & 12,209 & 10.14 \\
 \hline
Anonymous game & No & 90,581 & 75.23 \\
 & Yes & 29,830 & 24.77 \\
 \hline
Missing player policy & Normal & 120,135 & 99.77 \\
 & Wait & 276 & 0.23 \\
 \hline
Game reliability rating over 80 & No & 119,640 & 99.36 \\
 & Yes & 771 & 0.64 \\
 \hline
Voting on draw (type) & Hidden & 4,154 & 3.45 \\
 & Public & 116,257 & 96.55 \\
 \hline
Types of players & Member vs bots & 61,714 & 51.25 \\
 & Members & 58,492 & 48.58 \\
 & Mixed (members and bots) & 205 & 0.17 \\ \hline
\textbf{Variable Totals} &  & \textbf{120,411} & \textbf{100.00} \\
\hline
\end{tabular}
\end{table}

\subsection{Measuring inequality at the end of the game -- Gini coefficient }

To calculate the Gini coefficient we use the observation that it is equal to one‐half of the relative mean difference, following the formula \citep{Sen1973}:
\begin{equation} \label{eq:gini1}
G = \frac{1}{2n^2\mu} \sum_{a=1}^n \sum_{b=1}^n |x_a - x_b|
\end{equation}
where $a$ and $b$ denote individuals with observed values $x_a$ and $x_b$, respectively, $n$ is the total number of individuals, while $\mu$ is the arithmetic mean of all observations.

Formula \eqref{eq:gini1} can be transformed into an equivalent form, more convenient from a computational point of view, if data are sorted in non-decreasing order:
\begin{equation}
G = \frac{\sum_{i=1}^{n} (2i - n - 1) x_i}{n^2 \mu}
\end{equation}
where $i$ is the rank of the observation in the sorted set (from 1 to n), $n$ is the total number of observations within each game, $x_i$ denotes the value of the observation at rank $i$, while $\mu$ is the arithmetic mean of all observations in the game.

In our analysis, $x_i$ corresponds either to the number of supply centers or to all territories possessed by the player at the end of the game. (When investigating the role of communication for inequality within the game, we also calculate the Gini coefficient for private and public messages sent by players during the game, hypothesizing that greater inequality in communication may translate into greater wealth inequality.)

The range of expected values of the Gini coefficient is given by the game characteristics. For instance, in the Classic variant, there are 7 players, 34 supply centers, and the target is to have 18 supply centers to win the game. Therefore, the range of the Gini coefficient for the number of supply centers in a won game of the Classic variant is between 0.4202 (when all supply centers (SCs) are possessed by players and their distribution among players is: 2, 2, 3, 3, 3, 3, 18) and 0.8571 (if one player has at least 18 SCs, while remaining players have nothing). For a drawn game, it is possible to achieve values of the Gini coefficient lower than 0.4202, even exactly 0 (when all players have 1, 2, 3, or 4 SCs each).

\subsection{Econometric methods}

After having calculated the Gini coefficients (following the procedure described above) for each game using player-level data, we collapse the dataset to focus on game-level data to analyze the determinants of inequality resulting from interactions of players within the game of Diplomacy.

We regress the Gini coefficient for supply centers and for all territories on variables presented in Tables \ref{char1b} and \ref{char1}. We use the natural logarithm of the number of turns to improve the fit of the data to the models.

As our dependent variables are continuous within the range [0; 1), and the OLS estimator can predict values outside the standard unit interval, we resort to other methods. We run fractional logit regressions for the whole sample of games \citep{Papke1996, Wooldridge2010} and beta regressions after excluding one drawn game with both Gini coefficients equal to 0 \citep{Ferrari2004, Smithson2006}.
We use \texttt{fracreg} and \texttt{betareg} commands in Stata 19, respectively. 

Interestingly, even though econometric theory and software (e.g., Stata documentation) support the use of fractional models for Gini, to the best of our knowledge, there are no works using this method in economic investigations of inequality captured by the Gini coefficient. Works using beta regressions for this purpose are scarce, but existent \citep{Castellani2012, kerig2025100}.

\section{Results}

\subsection{Estimations of the Gini coefficient}

For the whole sample of games analyzed the Gini coefficient is equal to 0.5617 for supply centers and 0.5206 for all territories in possession of players at the end of the game. For all types of games the Gini coefficient for supply centers is higher than the latter due to the key focus of players on supply centers (see Table \ref{Gini_est}).

The Gini coefficient is higher for games played by a bigger number of players, won games, games with no communication, with the “points-per-supply-center" scoring system, password-protected games, anonymous games, with "wait" missing player policy, games with reliability ranking over 80, and with hidden voting on draw.

Importantly, games played only by human players are characterized by the highest mean value of Gini coefficient, while games in which one human player plays with agents/bots have the lowest. Games with mixed types of players are closer to human-only games.

\begin{table}[htbp]
\centering
\caption{Estimates of Gini coefficient at the end of the game}
\label{Gini_est}
\small
\begin{tabular}{lcccccccc}
\hline
\textbf{Gini coefficient} & \multicolumn{4}{c}{\textbf{Gini coefficient for supply centers}} & \multicolumn{4}{c}{\textbf{Gini coefficient for all territories}} \\
\textbf{Variable} & \textbf{Mean} & \textbf{SE} & \multicolumn{2}{c}{\textbf{95\% conf. interval}} & \textbf{Mean} & \textbf{SE} & \multicolumn{2}{c}{\textbf{95\% conf. interval}} \\ \hline
Variant & \\
\hspace{1em}Classic & 0.5567 & 0.0005 & 0.5558 & 0.5576 & 0.5134 & 0.0004 & 0.5125 & 0.5143 \\
\hspace{1em}World Diplomacy IX & 0.7965 & 0.0018 & 0.7930 & 0.8001 & 0.7807 & 0.0019 & 0.7771 & 0.7844 \\
\hspace{1em}The Ancient Mediterranean & 0.5202 & 0.0010 & 0.5181 & 0.5222 & 0.4964 & 0.0010 & 0.4944 & 0.4984 \\
\hspace{1em}Classic - Chaos & 0.8800 & 0.0074 & 0.8655 & 0.8945 & 0.8601 & 0.0094 & 0.8417 & 0.8786 \\
\hspace{1em}Modern Diplomacy II & 0.6972 & 0.0020 & 0.6933 & 0.7011 & 0.6718 & 0.0020 & 0.6679 & 0.6758 \\
\hspace{1em}Fall of the American Empire IV & 0.7128 & 0.0026 & 0.7078 & 0.7179 & 0.6759 & 0.0026 & 0.6708 & 0.6809 \\
\hspace{1em}Known World 901 & 0.7702 & 0.0109 & 0.7489 & 0.7915 & 0.7135 & 0.0110 & 0.6920 & 0.7351 \\ \hline
Gameover & \\
\hspace{1em}Drawn & 0.4866 & 0.0006 & 0.4854 & 0.4877 & 0.4505 & 0.0006 & 0.4493 & 0.4516 \\
\hspace{1em}Won & 0.6602 & 0.0003 & 0.6597 & 0.6607 & 0.6125 & 0.0003 & 0.6119 & 0.6130 \\ \hline
Communication system &\\
\hspace{1em}No Press & 0.6153 & 0.0009 & 0.6136 & 0.6170 & 0.5776 & 0.0009 & 0.5759 & 0.5793 \\
\hspace{1em}Public Press & 0.5848 & 0.0029 & 0.5791 & 0.5906 & 0.5476 & 0.0029 & 0.5420 & 0.5532 \\
\hspace{1em}Regular & 0.5525 & 0.0005 & 0.5515 & 0.5534 & 0.5107 & 0.0005 & 0.5098 & 0.5116 \\
\hspace{1em}Rulebook & 0.6004 & 0.0040 & 0.5926 & 0.6081 & 0.5619 & 0.0039 & 0.5542 & 0.5696 \\ \hline
Scoring system & \\
\hspace{1em}Points-per-supply-center & 0.6353 & 0.0006 & 0.6341 & 0.6365 & 0.5922 & 0.0006 & 0.5910 & 0.5934 \\
\hspace{1em}Sum-of-squares & 0.5993 & 0.0018 & 0.5959 & 0.6028 & 0.5637 & 0.0018 & 0.5603 & 0.5672 \\
\hspace{1em}Unranked & 0.5105 & 0.0007 & 0.5093 & 0.5118 & 0.4689 & 0.0006 & 0.4677 & 0.4702 \\
\hspace{1em}Winner-takes-all & 0.6018 & 0.0007 & 0.6004 & 0.6032 & 0.5631 & 0.0007 & 0.5617 & 0.5645 \\ \hline
Game with a password & \\
\hspace{1em}No & 0.5583 & 0.0005 & 0.5574 & 0.5592 & 0.5169 & 0.0005 & 0.5160 & 0.5178 \\
\hspace{1em}Yes & 0.5919 & 0.0011 & 0.5897 & 0.5941 & 0.5537 & 0.0011 & 0.5515 & 0.5558 \\ \hline
Anonymous game & \\
\hspace{1em}No & 0.5460 & 0.0005 & 0.5450 & 0.5470 & 0.5039 & 0.0005 & 0.5029 & 0.5049 \\
\hspace{1em}Yes & 0.6096 & 0.0007 & 0.6083 & 0.6108 & 0.5713 & 0.0007 & 0.5700 & 0.5725 \\ \hline
Missing player policy & \\
\hspace{1em}Normal & 0.5617 & 0.0004 & 0.5608 & 0.5625 & 0.5206 & 0.0004 & 0.5197 & 0.5214 \\
\hspace{1em}Wait & 0.5835 & 0.0049 & 0.5738 & 0.5931 & 0.5463 & 0.0053 & 0.5359 & 0.5567 \\ \hline
Game reliability rating over 80 & \\
\hspace{1em}No & 0.5615 & 0.0004 & 0.5606 & 0.5623 & 0.5203 & 0.0004 & 0.5195 & 0.5212 \\
\hspace{1em}Yes & 0.6003 & 0.0034 & 0.5936 & 0.6070 & 0.5636 & 0.0035 & 0.5568 & 0.5704 \\ \hline
Voting on draw (type) & \\
\hspace{1em}Draw-votes-hidden & 0.6155 & 0.0015 & 0.6126 & 0.6184 & 0.5788 & 0.0015 & 0.5759 & 0.5818 \\
\hspace{1em}Draw-votes-public & 0.5598 & 0.0004 & 0.5589 & 0.5607 & 0.5185 & 0.0004 & 0.5177 & 0.5194 \\ \hline
Types of players & \\
\hspace{1em}Member vs bots & 0.5090 & 0.0007 & 0.5077 & 0.5103 & 0.4672 & 0.0006 & 0.4660 & 0.4685 \\
\hspace{1em}Members & 0.6173 & 0.0005 & 0.6164 & 0.6182 & 0.5768 & 0.0005 & 0.5759 & 0.5777 \\
\hspace{1em}Mixed (members and bots) & 0.5908 & 0.0091 & 0.5730 & 0.6086 & 0.5544 & 0.0088 & 0.5370 & 0.5717 \\ \hline
\textbf{Total} & 0.5617 & 0.0004 & 0.5609 & 0.5626 & 0.5206 & 0.0004 & 0.5198 & 0.5214\\
\hline
\end{tabular}
\end{table}

\subsection{Estimations of the determinants of the Gini coefficient}\label{sec:estim}

The main results of our analysis of the determinants of inequality resulting from interactions of players within the game of Diplomacy are presented in Table \ref{tab:Gini_frac1} (for fractional logit regressions) and in Table \ref{tab:Gini_beta1} (for beta regressions) in the Appendix. The estimation results are very similar for both methods and offer interesting insights into the determinants of the Gini coefficient measured both for supply centers and all territories.
 
As in the case of the results of descriptive analysis presented above, there are significant differences in the value of the Gini coefficient across variants of the game which can be largely attributed to the number of players. A higher number of players is associated with greater wealth inequality at the end of the game. The Classic variant of Diplomacy involves 7 players. “The Ancient Mediterranean", which exhibits persistently lower values of Gini, is played only by 5 players. “Modern Diplomacy II" and “Fall of the American Empire IV" are played by 10 players, “Known World 901" by 15, while “World Diplomacy IX" is played by 17 players. “Classic Chaos” involves as many as 34 players and is characterized by the highest levels of inequality. 
 
Diplomacy is a dynamic game, and the number of turns for finished games is important for final inequality. Longer games result in less equitable outcomes. Importantly, this relationship is nonlinear and can be proxied by a logarithmic specification. On the other hand, phase duration has a negative impact on inequality. When players have more time, they can more easily prevent certain threats arising during the game.
 
Consistent with simple intuition, won games are associated with significantly greater inequality than drawn games.  

There are significant differences across scoring systems, with the “points-per-supply-center” option typically generating the greatest inequalities.

Communication rules are an important driver of inequality. However, here the results of regressions are different compared to the content of Table \ref{Gini_est}. The positive coefficients for Regular and Rulebook Press (which allow for both private and public communication) imply that the possibility of conducting multiple parallel negotiations, building coalitions, bluffing and betraying significantly increases wealth inequality at the end of the game compared to no-communication match. Restricting communication to public messages only offers smaller opportunities: the resulting Gini is lower but still higher than under no communication.

As mentioned earlier, detailed data on communication is not available for the whole dataset, but only for a subset of games. In our case (after data cleaning), only 43,267 games can be analyzed. First, we include the sum of private and public messages sent (models 2a, 2b, 5a, and 5b). We find that the scale of communication activity is important for reducing inequality at the end of the game. Importantly, the amount of public messages sent has a stronger negative impact on Gini coefficients than private communication. In models 3a, 3b, 6a, and 6b, we add inequalities in communication captured by the Gini coefficients referring both to private and public messages sent. The results confirm that the overall communication activity reduces inequality, but, as expected, greater inequality in communication (e.g., dominance of one player) translates into greater inequality in terms of conquered supply centers or all territories. Notably, the Gini coefficient for private messages has a more pronounced impact on the wealth inequality than the one regarding public messages. 
 
Among other game parameters, password protection and higher game reliability are consistently associated with lower Gini coefficients. For anonymous games, the coefficient is negative, but not always statistically significant. Public decisions to draw the game are associated with greater inequality in the baseline models and are negative for the subsample of games with communication data, while the missing player policy is statistically significant only in baseline models (1a, 1b, 4a and 4b).

In our regressions, games involving mixed player types (members and bots) typically are characterized by the highest values of the Gini coefficient of all games, with the exception of model specifications including inequality in communication, where games played only by humans exhibit the highest inequality at the end of the game which could possibly reflect some AI deficiencies in communication at the time the analyzed games were played.

We aimed to conduct a comparative analysis of games across player types to better understand the human-AI cooperation and competition patterns. Regressions run for different player types separately in general show that the determinants of the Gini coefficients exhibit similar patterns in terms of direction and statistical significance. However, rigorous analysis turned out to be methodologically challenging. First, we need to note a small sample size of mixed-player games (n $=$ 205).  Second, the variety of games involving bots (e.g., in terms of communication or scoring systems) is much lower than that of human-only games. The attempts to constrain the sample to include games of the same characteristics were unsuccessful. For instance, imposing the characteristics of “Member vs bots" games as restrictions on human-played games yielded only two observations, which is insufficient for meaningful analysis. This lack of direct comparability can be interpreted as a sign of complementarity between humans and AI rather than substitutability, at least in the context of the Diplomacy game. Individuals appear to be driven by different motivations when choosing between available modes of the game.

Finally, it is worth mentioning that the beta regressions presented in Table \ref{tab:Gini_beta1} include a precision parameter (scale), which is positive and statistically significant across all specifications, indicating that the model adequately captures the variance in the Gini coefficient within the interval of (0,1).

\section{Discussion}

This research used Meta’s web diplomacy dataset to investigate and describe the distribution of winnings through economic models of inequality. Specifically, we analyze players' number of supply centers and all territories at the end of the game. Through this, we take territories to be the central representation of wealth assets within the game. We consider the Gini coefficient in regard to different variables in the game, such as game size, game length and communication (private and public messages sent). Throughout all the games, the Gini coefficient of  G = 0.5617 suggests that the inequality in Diplomacy reflects a moderate-to-high score, comparable to highly unequal societies. Another finding is that game variants with higher numbers of players produce higher inequality, as seen in the comparison of the Gini coefficient (0.5567 vs. 0.8800) of the “Classic" variant (7 players) and the “Classic - Chaos" variant (34 players). Additionally, game length matters; the longer the game, the greater the inequality tends to be. This is likely because as the game progresses, advantages are compounded: the powerful become more powerful, rather than the board readjusting to the equilibrium found in the board at the start. We have also found that communication impacts inequality. Generally, a game that has an unequal distribution of messages has greater wealth inequality. But games in which players have similar amounts of messages tend to produce more equal outcomes. The nature of this communication is important; in matches that allowed private messaging, there was increased inequality likely due to players being able to privately coordinate attacks, bluffs, and betrayals. From an equality perspective, more communication is beneficial as long as it is equally distributed communication. Or, from the opposite perspective, if a player has dominance in communication, they are more likely to dominate the board. This leaves room for further analysis of the networks formed by communication; which players and when players communicate with is likely to be significant in predicting their success. To recap, we discovered the following dependencies: 

\begin{itemize}

\item	more players $\rightarrow$ more inequality
\item	longer games $\rightarrow$ more inequality 
\item	elimination $\rightarrow$ more inequality 
\item	total communication $\rightarrow$ less inequality 
\item	communication inequality $\rightarrow$ more inequality 

\end{itemize}

\noindent
\textbf {Economic discussion of inequality in Diplomacy and countries:}
If a game of \emph{Diplomacy} were treated as a country, its ``economy'' would be represented by the wealth of the players. In this sense, the Gini coefficient of $0.5617$ captures a central feature of the game: \emph{Diplomacy} is not merely producing structurally unequal outcomes, but it is also in line with the wealth inequality of a range of middle-size countries: United Kingdom -- 0.58, South Korea 0.57, Poland
-- 0.57, Italy -- 0.57, and Spain -- 0.56. This is in contrast with both very highly unequal countries, such as Brazil, Russia, and South Africa (0.81 or more in the Classic Chaos variant with 0.88), and low Gini countries such as Belgium (0.47) and Slovakia (0.38). All wealth Gini coefficients are taken from the UBS Global Wealth Report, \cite{ubs2025globalwealth} p.30. 

When comparing Diplomacy’s Gini coefficient to those of modern nations, it is critical to account for the game's unique institutional landscape. Unlike countries with governments to enforce contracts, protect property rights, and provide formal dispute resolution, Diplomacy requires players to self-regulate and enforce their own social rules. Given the absence of standard institutions, one may speculate that Diplomacy’s inequality rate is lower than one might expect. This may imply that either the game’s rules and structure limit extreme inequality, or players themselves restrict it through self-enforcement. The latter suggests that beyond the \cite{piketty2014capital} argument that resource concentration is an endogenous feature of competitive systems, these systems also spontaneously generate informal governance (or endogenous institutions).

\medskip

\noindent
\textbf {Institutions and communication:} 
Diplomacy is a useful sandbox to explore how basic communication rules can shape inequality. One explanation for the reduction of inequality in matches with only public messages is that when only public messages are allowed, the public consequences of deception and plotting are immediate. Because of this fact, we can infer that moves or plays that advantage one player or a small coalition are limited, either by the other players or by themselves. This suggests not only a public immediate punishment for such self-promoting (and thus harming other players), but also perhaps a self-awareness and consequently a self-restraint from players that might have sought out personal advantage in private messages. We can therefore speculate that in systems without institutions enforcing social laws, public accountability reduces self-promoting and other-harming actions, and thus reduces inequality.

Also, winning is not the same as cooperation. Diplomacy-playing AI systems may achieve high scores by exploiting coordination opportunities without fully understanding human communicative norms. This is why evaluations such as \cite{wongkamjan2024more,wongkamjan-etal-2025-trust} are important.

\noindent
\textbf {Lens of behavioral economics:}
The strategic environment of Diplomacy constitutes an interesting laboratory for behavioral economics. Diplomacy is unique because, as the game progresses, the circumstances of the game can force a player to change his goals as he may find it impossible to reach a solo victory and instead push for negotiating a game-wide draw (driven by self-preservation). Dominance and victory are not a given in the game. In line with the common philosophy among players (which can be called the rational play hypothesis), if every player plays the game rationally, the game will end in a draw. Nevertheless, when a player cannot win, he may give up rational calculations and engage in emotionally charged strategies, e.g., pursuing revenge. 
Future research could determine to what extent such seemingly irrational behavior is only a kind of noise, or, as emphasized by the perspective of behavioral economics, it can be a systematic feature of the game, providing insights into how humans and AI agents operate under uncertainty, especially when there is no centralized enforcement.

\medskip
\noindent
\textbf{Limitations:}
In our framework, wealth is seen as either supply centers or all territories. We do not include forms of intangible wealth such as player's position with regard to friends/enemies (that can be capitalized over the course of the game), alliances, network position, reputation, relational wealth, etc.
More precisely, when studying inequality purely from the accumulation of assets, we face limitations in understanding the full picture of inequality. \cite{Sen1973} argues that an exclusive focus on wealth distribution is inadequate because individuals have different needs and abilities to convert resources into real opportunities. This perspective suggests that evaluating inequality within a game should additionally account for the ``real opportunities" players have to pursue their objectives, not just their current resource count.

Therefore, apart from not taking into account the intangible wealth, another limitation refers to the fact that we did not control for player ability. In all likelihood, there are significant differences in the values of the Gini coefficient between beginner vs beginner games, beginner vs advanced games, and advanced vs advanced games. It is also possible that the coefficients of determinants of the wealth inequality might be shaped by this characteristic.
Guided by the perspective of behavioral economics, we can speculate to what extent the estimates of the Gini coefficients and their determinants are biased or shaped by irrational or boundedly rational moves by players losing their position who may, e.g., damage their wealth holdings in order to sabotage other players. 

Finally, by using Diplomacy data, we are understanding inequality in a very specific environment, with its own cultural biases and limitations. Diplomacy data (especially dialogues) don’t directly reflect real-world human interactions, but are produced within a historically specific context of hobby-game culture and its Eurocentric, competitive, and rule-bound environment.  \citet{trammell2023privilege} argues that hobby games and geek culture developed within historically privileged, racially homogeneous, and often male-dominated networks. 
A methodological implication is that Diplomacy data should be described as a valuable but culturally bounded benchmark. It is excellent for studying strategic communication, negotiation under uncertainty, alliance formation, and deception in a controlled game environment. However, researchers should avoid treating it as a transparent proxy for universal human social intelligence.

\section{Conclusions and future work}

This paper provides the first comprehensive analysis of wealth inequality in the game of Diplomacy, filling a gap in research that has largely emphasized tactics, cooperation, and deception (among humans and AI agents, cf. Section \ref{sec:lit} ) rather than distributional outcomes. Using more than one million anonymized records of players’ end-game winnings, measured in supply centers and territories, the study calculates a Gini coefficient of 0.56, indicating moderate-to-high inequality comparable to that of countries such as Spain and South Korea. Fractional logit and beta regression results show that inequality is shaped not only by individual skill but also by game rules, communication structures, and path-dependent accumulation. At the same time, greater overall communication activity tends to reduce inequality, while unequal communication dominated by a single speaker is associated with greater wealth concentration.

Our findings also suggest that the presence of AI agents significantly affects wealth distribution, supporting the use of Diplomacy as a laboratory for studying inequality, strategic interaction, and human–AI collaboration and competition (even though 
the differences in the Gini coefficient may stem from a self-selection to games with AI by humans).

In future studies, we plan to investigate (1) Dynamic inequality by turn (how does inequality change over time/turns); and (2) Communication networks (who speaks to whom) and contents (sentiments and evolution of messages). More generally, games offer a medium for also exploring the perspective of institutional economics, behavioral economics, and information economics.

This work not only offers insights into the Diplomacy game but also provides a lens through which to examine resource competition in other complex and non-cooperative social environments.

\bigskip

\noindent
\textbf{Authors' Contributions.} 
JW:  Conceptualization, Methodology, Software, Validation, Investigation, Data Curation and Analysis, Writing; 
AZ: Methodology, Software, Validation, Investigation, Data Extraction, Curation and Analysis, Writing; 
WZ:   Methodology, Preliminary data analysis, Preliminary Data Curation,   and Writing; 
KR:  Conceptualization, Methodology, Preliminary data curation and analysis,  Resources and Contracts, Data Curation, Writing.

\noindent
\textbf{Use of AI tools:} No part of this article was written by AI. In bibliography research we used Google Scholar, OpenAI, and Gemini.\\  

\noindent
\textbf{Code and Data Availability:}  The code is available from Github and on request. 
The Diplomacy data release by META was licensed to the authors through 
{\scriptsize\url{https://ai.meta.com/research/request-for-proposal/towards-human-AI-cooperation/}} 
(for which the authors are grateful).

\bibliographystyle{plainnat}
{\small

}
\newpage
\newgeometry{margin=0.5in}
\section*{}\label{app:tabs}
\begin{center}
    {\large \textbf{APPENDIX}}

\end{center}
The descriptions of these Tables \ref{tab:Gini_frac1} and \ref{tab:Gini_beta1} appear in Section \ref{sec:estim}. Note that both tables are split (which is noted).
%

%
\begin{table}[H]
\centering
\begin{threeparttable}
\caption{Determinants of the Gini coefficient at the end of the game (fractional logit estimation results)}
\label{tab:Gini_frac1}
\footnotesize
\setlength{\tabcolsep}{4pt}
\begin{tabular}{lcccccc}
\hline
Model & (1) & (2) & (3) & (4) & (5) & (6) \\
Variables & \multicolumn{3}{c}{\textbf{Gini coefficient for supply centers}} & \multicolumn{3}{c}{\textbf{Gini coefficient for all territories}} \\
 \hline
\multicolumn{7}{l}{{Variant (Reference category: Classic (7 players))}} \\
\hspace{1em}World Diplomacy IX (17 players) & 0.591*** & 0.705*** & 0.644*** & 0.636*** & 0.733*** & 0.666*** \\
 & (0.0077) & (0.0101) & (0.0108) & (0.0073) & (0.0095) & (0.0101) \\
\hspace{1em}The Ancient Mediterranean (5 players) & -0.332*** & -0.397*** & -0.387*** & -0.214*** & -0.276*** & -0.267*** \\
 & (0.0038) & (0.0044) & (0.0047) & (0.0038) & (0.0043) & (0.0047) \\
\hspace{1em}Classic - Chaos (34 players) & 1.576*** & 1.836*** & 1.725*** & 1.556*** & 1.777*** & 1.660*** \\
 & (0.0397) & (0.0660) & (0.0611) & (0.0406) & (0.0610) & (0.0576) \\
\hspace{1em}Modern Diplomacy II (10 players) & 0.234*** & 0.280*** & 0.255*** & 0.283*** & 0.323*** & 0.296*** \\
 & (0.0069) & (0.0081) & (0.0083) & (0.0065) & (0.0077) & (0.0079) \\
\hspace{1em}Fall of the American Empire IV (10 players) & 0.225*** & 0.291*** & 0.266*** & 0.198*** & 0.257*** & 0.229*** \\
 & (0.0082) & (0.0102) & (0.0106) & (0.0075) & (0.0091) & (0.0095) \\
\hspace{1em}Known World 901 (15 players) & 0.487*** & 0.619*** & 0.563*** & 0.325*** & 0.466*** & 0.407*** \\
 & (0.0335) & (0.0466) & (0.0428) & (0.0312) & (0.0436) & (0.0400) \\
Natural log of turns & 0.800*** & 0.603*** & 0.597*** & 0.860*** & 0.670*** & 0.664*** \\
 & (0.0033) & (0.0067) & (0.0073) & (0.0030) & (0.0059) & (0.0064) \\
Gameover: Won & 0.466*** & 0.377*** & 0.365*** & 0.387*** & 0.285*** & 0.275*** \\
 & (0.0020) & (0.0030) & (0.0030) & (0.0020) & (0.0030) & (0.0030) \\
\multicolumn{7}{l}{{Communication system (Reference category: No Press)}} \\
\hspace{1em}Public Press Only & 0.0794*** & 0.0463* & 0.0726*** & 0.0667*** & 0.0251 & 0.0473* \\
 & (0.0082) & (0.0271) & (0.0262) & (0.0079) & (0.0253) & (0.0247) \\
\hspace{1em}Regular & 0.152*** & 0.189*** & 0.269*** & 0.140*** & 0.166*** & 0.262*** \\
 & (0.0037) & (0.0081) & (0.0110) & (0.0037) & (0.0080) & (0.0108) \\
\hspace{1em}Rulebook & 0.147*** & 0.163*** & 0.245*** & 0.133*** & 0.140*** & 0.240*** \\
 & (0.0112) & (0.0128) & (0.0148) & (0.0107) & (0.0124) & (0.0143) \\
\multicolumn{7}{l}{{Scoring system (Reference category: Points-per-supply-center)}} \\
\hspace{1em}Sum-of-squares  & -0.0306*** & -0.0468*** & -0.0456*** & -0.0290*** & -0.0488*** & -0.0477*** \\
 & (0.0054) & (0.0064) & (0.0065) & (0.0053) & (0.0062) & (0.0063) \\
\hspace{1em}Unranked & -0.0681*** & -0.0805*** & -0.0763*** & -0.0595*** & -0.0768*** & -0.0739*** \\
 & (0.0104) & (0.0111) & (0.0113) & (0.0097) & (0.0102) & (0.0103) \\
\hspace{1em}Winner-takes-all & -0.0405*** & -0.0363*** & -0.0357*** & -0.0394*** & -0.0431*** & -0.0435*** \\
 & (0.0030) & (0.0035) & (0.0036) & (0.0030) & (0.0034) & (0.0035) \\
Game has a password & -0.0648*** & -0.0455*** & -0.0444*** & -0.0594*** & -0.0391*** & -0.0404*** \\
 & (0.0037) & (0.0040) & (0.0042) & (0.0036) & (0.0038) & (0.0040) \\
Phase duration & -2.40e-06** & 3.18e-06** & 2.35e-06* & -1.58e-06 & 3.90e-06*** & 3.33e-06*** \\
 & (1.04e-06) & (1.30e-06) & (1.34e-06) & (9.90e-07) & (1.22e-06) & (1.26e-06) \\
\hline
\end{tabular}
\begin{tablenotes}
\footnotesize
\item \leavevmode\kern-\scriptspace\kern-\labelsep Note: Robust standard errors in parentheses. *** p$<$0.01, ** p$<$0.05, * p$<$0.1.
\end{tablenotes}
\end{threeparttable}
\end{table}

\addtocounter{table}{-1}
\begin{table}[H]
\centering
\begin{threeparttable}
\caption{(\textit{Continued.})  Determinants of the Gini coefficient at the end of the game (fractional logit estimation results)}
\label{tab:Gini_frac1}
\footnotesize
\setlength{\tabcolsep}{4pt}
\begin{tabular}{lcccccc}
\hline
Model & (1) & (2) & (3) & (4) & (5) & (6) \\
Variables & \multicolumn{3}{c}{\textbf{Gini coefficient for supply centers}} & \multicolumn{3}{c}{\textbf{Gini coefficient for all territories}} \\
 \hline
Anonymous game & -0.0086*** & -0.0079** & -0.0079** & -0.0046 & -0.0065** & -0.0061* \\
 & (0.0033) & (0.0033) & (0.0034) & (0.0032) & (0.0033) & (0.0033) \\
\multicolumn{7}{l}{{Player types (Reference category: Member vs bots)}} \\
\hspace{1em}Members & 0.245*** & 0.378*** & 0.335*** & 0.235*** & 0.354*** & 0.339*** \\
 & (0.0109) & (0.0167) & (0.0467) & (0.0102) & (0.0151) & (0.0502) \\
\hspace{1em}Mixed (members and bots) & 0.315*** & 0.464*** & 0.240** & 0.316*** & 0.459*** & 0.0856 \\
 & (0.0255) & (0.0898) & (0.0992) & (0.0243) & (0.0956) & (0.1220) \\
Missing player policy: Wait & -0.0596*** & 0.0120 & 0.0059 & -0.0601*** & 0.0002 & -0.0022 \\
 & (0.0193) & (0.0205) & (0.0202) & (0.0192) & (0.0208) & (0.0207) \\
Game reliability rating over 80 & -0.0664*** & -0.0245 & -0.0172 & -0.0662*** & -0.0297* & -0.0215 \\
 & (0.0111) & (0.0160) & (0.0160) & (0.0110) & (0.0157) & (0.0158) \\
Draw type: Public voting & 0.0202*** & -0.0209*** & -0.0246*** & 0.0204*** & -0.0183*** & -0.0220*** \\
 & (0.0054) & (0.0069) & (0.0070) & (0.0053) & (0.0068) & (0.0068) \\
Sum of private messages sent &  & -8.94e-05*** & -6.46e-05*** &  & -8.56e-05*** & -5.97e-05*** \\
 &  & (5.04e-06) & (4.76e-06) &  & (4.66e-06) & (4.51e-06) \\
Sum of public messages sent &  & -0.0002*** & -0.0001*** &  & -0.0001*** & -0.0001*** \\
 &  & (3.24e-05) & (2.54e-05) &  & (2.70e-05) & (2.23e-05) \\
Gini coeff. for private messages &  &  & 0.160*** &  &  & 0.200*** \\
 &  &  & (0.0163) &  &  & (0.0156) \\
Gini coeff. for public messages &  &  & 0.140*** &  &  & 0.127*** \\
 &  &  & (0.0108) &  &  & (0.0105) \\
Constant & -2.420*** & -1.906*** & -2.054*** & -2.738*** & -2.210*** & -2.410*** \\
 & (0.0167) & (0.0294) & (0.0568) & (0.0155) & (0.0265) & (0.0583) \\
Observations & 120,411 & 43,267 & 37,758 & 120,411 & 43,267 & 37,758 \\
\hline
\end{tabular}
\begin{tablenotes}
\footnotesize
\item \leavevmode\kern-\scriptspace\kern-\labelsep Note: Robust standard errors in parentheses. *** p$<$0.01, ** p$<$0.05, * p$<$0.1.
\end{tablenotes}
\end{threeparttable}
\end{table}

\begin{table}[htbp]
\centering
\begin{threeparttable}
\caption{Determinants of the Gini coefficient at the end of the game (beta regression estimation results)}
\label{tab:Gini_beta1}
\footnotesize
\setlength{\tabcolsep}{4pt}
\begin{tabular}{lcccccc}
\hline
Model & (1b) & (2b) & (3b) & (4b) & (5b) & (6b) \\
Variables & \multicolumn{3}{c}{\textbf{Gini coefficient for supply centers}} & \multicolumn{3}{c}{\textbf{Gini coefficient for all territories}} \\
 \hline
\multicolumn{7}{l}{{Variant (reference category: Classic)}} \\
\hspace{1em}World Diplomacy IX (17 players) & 0.549*** & 0.679*** & 0.620*** & 0.605*** & 0.712*** & 0.646*** \\
 & (0.0073) & (0.0097) & (0.0105) & (0.0071) & (0.0092) & (0.0099) \\
\hspace{1em}The Ancient Mediterranean (5 players) & -0.323*** & -0.392*** & -0.384*** & -0.209*** & -0.273*** & -0.264*** \\
 & (0.0039) & (0.0046) & (0.0050) & (0.0038) & (0.0045) & (0.0048) \\
\hspace{1em}Classic - Chaos (34 players) & 1.497*** & 1.807*** & 1.696*** & 1.501*** & 1.753*** & 1.636*** \\
 & (0.0372) & (0.0693) & (0.0637) & (0.0379) & (0.0620) & (0.0578) \\
\hspace{1em}Modern Diplomacy II (10 players) & 0.219*** & 0.270*** & 0.245*** & 0.273*** & 0.315*** & 0.289*** \\
 & (0.0069) & (0.0082) & (0.0085) & (0.0065) & (0.0077) & (0.0079) \\
\hspace{1em}Fall of the American Empire IV (10 players) & 0.201*** & 0.275*** & 0.250*** & 0.183*** & 0.245*** & 0.217*** \\
 & (0.0081) & (0.0104) & (0.0108) & (0.0074) & (0.0092) & (0.0096) \\
\hspace{1em}Known World 901 (15 players) & 0.443*** & 0.587*** & 0.532*** & 0.299*** & 0.445*** & 0.384*** \\
 & (0.0322) & (0.0467) & (0.0423) & (0.0305) & (0.0435) & (0.0394) \\
Natural log of turns & 0.824*** & 0.627*** & 0.619*** & 0.873*** & 0.687*** & 0.680*** \\
 & (0.0035) & (0.0073) & (0.0080) & (0.0030) & (0.0062) & (0.0068) \\
Gameover: Won & 0.459*** & 0.373*** & 0.361*** & 0.385*** & 0.284*** & 0.274*** \\
 & (0.0020) & (0.0030) & (0.0030) & (0.0020) & (0.0030) & (0.0030) \\
\multicolumn{7}{l}{{Communication system (reference category: No Press)}} \\
\hspace{1em}Public Press Only & 0.0824*** & 0.0545** & 0.0807*** & 0.0695*** & 0.0308 & 0.0533** \\
 & (0.0086) & (0.0275) & (0.0268) & (0.0080) & (0.0253) & (0.0251) \\
\hspace{1em}Regular & 0.156*** & 0.194*** & 0.275*** & 0.143*** & 0.170*** & 0.266*** \\
 & (0.0038) & (0.0083) & (0.0115) & (0.0037) & (0.0081) & (0.0111) \\
\hspace{1em}Rulebook & 0.151*** & 0.169*** & 0.252*** & 0.136*** & 0.144*** & 0.244*** \\
 & (0.0113) & (0.0131) & (0.0153) & (0.0108) & (0.0126) & (0.0146) \\
\multicolumn{7}{l}{{Scoring system (reference category: Points-per-supply-center)}} \\
\hspace{1em}Sum-of-squares & -0.0273*** & -0.0439*** & -0.0430*** & -0.0268*** & -0.0464*** & -0.0452*** \\
 & (0.0054) & (0.0065) & (0.0067) & (0.0053) & (0.0063) & (0.0064) \\
\hspace{1em}Unranked & -0.0702*** & -0.0830*** & -0.0785*** & -0.0595*** & -0.0772*** & -0.0744*** \\
 & (0.0111) & (0.0119) & (0.0120) & (0.0098) & (0.0105) & (0.0106) \\
\hspace{1em}Winner-takes-all & -0.0396*** & -0.0359*** & -0.0353*** & -0.0389*** & -0.0428*** & -0.0431*** \\
 & (0.0031) & (0.0036) & (0.0037) & (0.0030) & (0.0035) & (0.0036) \\
Has password & -0.0662*** & -0.0493*** & -0.0481*** & -0.0599*** & -0.0417*** & -0.0427*** \\
 & (0.0038) & (0.0042) & (0.0044) & (0.0036) & (0.0039) & (0.0041) \\
Phase duration & -2.48e-06** & 3.38e-06** & 2.53e-06* & -1.51e-06 & 4.07e-06*** & 3.46e-06*** \\
 & (1.09e-06) & (1.37e-06) & (1.40e-06) & (1.02e-06) & (1.27e-06) & (1.30e-06) \\
\hline
\end{tabular}
\begin{tablenotes}
\footnotesize
\item \leavevmode\kern-\scriptspace\kern-\labelsep Note: Robust standard errors in parentheses. *** p$<$0.01, ** p$<$0.05, * p$<$0.1.
\end{tablenotes}
\end{threeparttable}
\end{table}

\addtocounter{table}{-1}
\begin{table}[htbp]
\centering
\begin{threeparttable}
\caption{(\textit{Continued.}) Determinants of the Gini coefficient at the end of the game (beta regression estimation results)}
\label{tab:Gini_beta1}
\footnotesize
\setlength{\tabcolsep}{4pt}
\begin{tabular}{lcccccc}
\hline
Model & (1b) & (2b) & (3b) & (4b) & (5b) & (6b) \\
Variables & \multicolumn{3}{c}{\textbf{Gini coefficient for supply centers}} & \multicolumn{3}{c}{\textbf{Gini coefficient for all territories}} \\
 \hline
Anonymous game & -0.0083** & -0.0075** & -0.0076** & -0.0049 & -0.0067** & -0.0064* \\
 & (0.0034) & (0.0034) & (0.0035) & (0.0032) & (0.0033) & (0.0034) \\
\multicolumn{7}{l}{{Player types (reference category: Member vs bots)}} \\
\hspace{1em}Members & 0.245*** & 0.389*** & 0.334*** & 0.237*** & 0.362*** & 0.342*** \\
 & (0.0115) & (0.0179) & (0.0478) & (0.0103) & (0.0157) & (0.0518) \\
\hspace{1em}Mixed (members and bots) & 0.317*** & 0.466*** & 0.248** & 0.321*** & 0.467*** & 0.0971 \\
 & (0.0271) & (0.1000) & (0.0987) & (0.0249) & (0.0990) & (0.1210) \\
Missing player policy: Wait & -0.0580*** & 0.0157 & 0.0091 & -0.0595*** & 0.0016 & -0.0012 \\
 & (0.0192) & (0.0206) & (0.0203) & (0.0192) & (0.0209) & (0.0208) \\
Game reliability rating over 80 & -0.0673*** & -0.0241 & -0.0168 & -0.0672*** & -0.0296* & -0.0212 \\
 & (0.0111) & (0.0160) & (0.0161) & (0.0110) & (0.0157) & (0.0159) \\
Draw type: Public voting & 0.0208*** & -0.0213*** & -0.0252*** & 0.0201*** & -0.0186*** & -0.0224*** \\
 & (0.0054) & (0.0070) & (0.0071) & (0.0053) & (0.0069) & (0.0070) \\
Sum of private messages sent & & -8.92e-05*** & -6.39e-05*** & & -8.54e-05*** & -5.92e-05*** \\
 & & (5.13e-06) & (4.86e-06) & & (4.76e-06) & (4.60e-06) \\
Sum of public messages sent & & -0.000156*** & -0.00014*** & & -0.000126*** & -0.00011*** \\
 & & (3.23e-05) & (2.70e-05) & & (2.75e-05) & (2.50e-05) \\
Gini coeff. for private messages & & & 0.163*** & & & 0.200*** \\
 & & & (0.0172) & & & (0.0162) \\
Gini coeff. for public messages & & & 0.140*** & & & 0.129*** \\
 & & & (0.0112) & & & (0.0107) \\
Scale & 3.484*** & 3.846*** & 3.901*** & 3.615*** & 3.871*** & 3.912*** \\
 & (0.0057) & (0.0117) & (0.0127) & (0.0048) & (0.0094) & (0.0102) \\
Constant & -2.501*** & -1.998*** & -2.129*** & -2.785*** & -2.275*** & -2.469*** \\
 & (0.0175) & (0.0321) & (0.0591) & (0.0156) & (0.0277) & (0.0603) \\
Observations & 120,410 & 43,267 & 37,758 & 120,410 & 43,267 & 37,758 \\
\hline
\end{tabular}
\begin{tablenotes}
\footnotesize
\item \leavevmode\kern-\scriptspace\kern-\labelsep Note: Robust standard errors in parentheses. *** p$<$0.01, ** p$<$0.05, * p$<$0.1.
\end{tablenotes}
\end{threeparttable}
\end{table}

\end{document}